\documentclass[%
 reprint,
 amsmath,amssymb,
 aps,prl,
]{revtex4-2}

\usepackage{graphicx}
\usepackage{dcolumn}
\usepackage{bm}

\begin{document}

\preprint{APS/123-QED}

\title{Edge plasmons with anomalous dispersion in a truncated graphene nanoribbon}

\author{Denis V. Fateev}
\altaffiliation[Also with ]{Saratov State University named after N.G. Chernyshevsky, Saratov, Russia}
\email{Fateevdv@yandex.ru}
\author{Konstantin V. Mashinsky}%
\author{Olga V. Polischuk}%
\author{Viacheslav V. Popov}%

\affiliation{%
 Kotelnikov Institute of Radio Engineering and Electronics of the Russian Academy of Sciences (Saratov  Branch), Saratov, Russia\\
}%


\date{\today}

\begin{abstract}
This paper theoretically investigates the excitation of plasmons in a truncated long graphene nanoribbon (the nanoribbon length is by two orders of magnitude greater than its width). It is shown that, in addition to the well-known resonances of two-dimensional sheet and edge plasmons with normal dispersion, previously unknown edge plasmons with anomalous dispersion can be excited at the end edges of a nanoribbon. By scrutinizing the the electric charge and current density distributions in edge plasmon modes, we conclude that they are, in essence, the bound edge plasmon mode coupled to the quasi-continuum of two-dimensional sheet plasmons in a long truncated graphene nanoribbon. In drastic distinction from the two-dimensional sheet plasmons and ordinary edge plasmons with the normal dispersion, the oscillating electric current lines in edge plasmon mode with anomalous dispersion start and terminate exactly at the edges of the nanoribbon and therein the anomalous edge plasmons are similar to the surface plasmons localised on a plane boundary of three-dimensional plasma medium. The frequencies of edge plasmons with anomalous dispersion fall into terahertz frequency range for a submicron width of the nanoribbon. 
\end{abstract}

\maketitle


Two-dimensional (2D) graphene plasmons have many unusual physical properties and are suitable for a wide range of practical applications in terahertz (THz) nanoelectronics. The plasmon frequency can be tuned by electrostatic doping of the graphene \cite{Chen2012,Fei2012} that opens up prospects for creation of tunable optoelectronic devices. Graphene plasmons have been used for creation tunable THz metamaterials  \cite{Ju2011}. Magnetoplasmons make it possible to study the influence of magnetic field on the properties of graphene  \cite{Crassee2012}. Plasmonic devices based on multilayer graphene-dielectric structures are applicable in infrared optical devices  \cite{Yan2012}.  It was shown that plasmons in graphene-boron nitride heterostructures can have fairly low losses due to similarity of the symmetry of the crystal lattices in these materials  \cite{Woessner2015}.

Unlike the 2D plasmons, propagating over the plane of 2D electron system (2DES) \cite{Theis1980,Chaplik1985,Wunsch2006,Hwang2007}, the edge (magneto)plasmons are the collective excitations of free charge carriers confined to the border of 2DES. Theoretical models describing the edge plasmons in 2DES were proposed at the end of the last century \cite{Volkov1985,Fetter1985,Wu1985,Fetter1986,Nazin1987,Volkov1988}, also for a 2DES with a defuze, periodic,  or non-uniform edge \cite{nazin1988edge,shikin1989edge,mikhailov1995magnetoplasma}.

Edge magnetoplasmons in 2DES were observed experimentally in \cite{Allen1983} in the THz frequency range in an array of micron-diameter disks produced on a GaAs/AlGaAs heterostructure, and at the edge of bounded 2DES on the surface of liquid helium  \cite{Mast1985,Glattli1985} at megahertz frequencies.

Since the discovery of graphene \cite{Novoselov2004,Novoselov2005}, its unique electronic properties \cite{CastroNeto2009} have triggered the research interest in plasma oscillations in graphene \cite{Crassee2012,Wunsch2006,Hwang2007,Jablan2009,Falkovsky2008,Hanson2008,Koppens2011,Grigorenko2012,Low2014,GarciaDeAbajo2014,Cui2021}. Edge plasmons in graphene were theoretically studied in \cite{Nikitin2011,Hou2016} and observed experimentally using the near-field infrared nanoscopy in  \cite{Fei2015, Nikitin2016,Li2017,Wang2021}. Edge collective states is a fairly general phenomenon for 2D materials (layered van der Waals crystals) of various types and geometric shapes. Edge plasmons in a monolayer of black phosphorus  \cite{Bao2016} and phonon-polaritons in layered van der Waals crystals of h-BN, $\alpha$-MoO$_3$, and WSe$_2$ have been studied theoretically and experimentally   \cite{Li2017,Huang2021,Duan2022}.

This paper predicts previously unknown edge plasmon modes with anomalous dispersion in a long truncated graphene nanoribbon (the length of the nanoribbon significantly exceeds its width). 

\begin{figure}[b]
\includegraphics{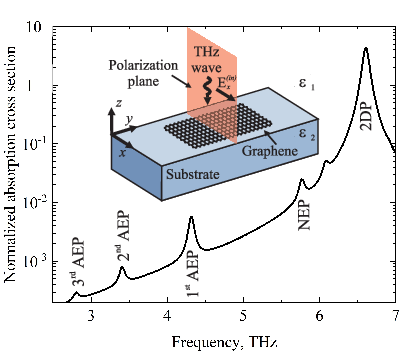}
\caption{\label{fig:1} Absorption cross-section of graphene nanoribbon (normalized to the geometric area of the nanoribbon) with width of $w = 0.5~{\rm{ \mu m}}$ exibits the resonances of the fundamental  2D sheet plasmon mode (2DP), fundamental mode of the edge plasmon mode with the normal dispersion (NEP), and edge plasmon modes with anomalous dispersion (AEP). The inset shows the schematic view of the structure under consideration (the nanoribbon length-to-width ratio is shown not in scale for visual convenience).}
\end{figure}

We consider the normal incidence of electromagnetic (EM) wave onto the plane of a long graphene truncated nanoribbon of a rectangular shape (inset in Fig.~\ref{fig:1}). The submicron width $w$ of the nanoribbon ensures excitation of the  plasmon modes across the nanoribbon in THz frequency range. The length of the graphene nanoribbon $l$ is comparable to the length of the THz EM wave and is assumed to be equal to $l = 130~\mu$m in all calculations. Graphene is located on a semi-infinite dielectric substrate with a permittivity ${\varepsilon _2}=4.5$ (characteristic of boron nitride). An external THz wave with the electric field polarized across the graphene nanoribbon is incident on the graphene from free space (${\varepsilon _1}=1$). To ensure a resonant plasmonic response in THz frequency  range, the Fermi energy of charge carriers in graphene is chosen 150 meV (for definiteness, it is assumed that the free charge carriers in graphene are electrons), and the scattering time of their momentum is 2 ps  \cite{DeFazio2019}. No external magnetic field is applied to the system.

The EM problem is solved by using the self-consistent EM approach based on the integral equation method \cite{Mashinsky2024} with assuming the time dependence of oscillating quantities $\propto\exp( - i\omega t)$. This method is described in detail in the Supplementary Material \cite{supp}. The main steps of the integral equation method are the following. (i) Induced oscillating fields and electric currents in the Maxwell equations and EM boundary conditions are represented by the Fourier integrals, that leads to the transformation of differential EM equations into the algebraic form. (ii) Using the Ohm's law for graphene with the local dynamic conductivity \cite{Jang2014}, the system of two integral equations is formed for the components of 2D electric current density $j_x (x,y)$ and $j_y (x,y)$ within the area of the graphene nanoribbon. (iii) The integral equations are solved by using the Galerkin procedure expanding the components of the induced electric current densities into the series of orthogonal Legendre polynomials. (iv) Numerical solution of the obtained system of linear algebraic equations is carried out with its truncation ensuring desired convergence of the solution. (v) If needed, the induced electric (and magnetic) fields at any point of the structure are calculated using their relationships with the electric current density in graphene nanoribbon obtained in the previous steps of the method.  (vi) The absorption cross-section of graphene nanoribbon and the instantaneous spatial distributions of the oscillating electric charge and current densities in graphene nanoribbon are calculated.

In a long graphene nanoribbon, $w \ll l$, an incident wave excites different plasmon modes. The electric field of the incident wave, polarized across the nanoribbon (along the $x$-axis), induces electric charge motion (plasmon currents) in the graphene in this direction. The interference of counterpropagating plasma waves reflected from the side edges of the nanoribbon excites a series of 2D sheet plasmon resonances corresponding to standing plasma waves. Strictly speaking, each plasmon mode in a confined structure cannot be described by a single wave vector. In fact, each plasmon mode contains a continuous spectrum of the wave vectors generated by plasmon diffraction at the edges of the structure. Thus, any plasmon mode in a confined structure is not an isolated harmonic oscillation in space. However, in most cases, it is possible to introduce a single effective wave vector, which allows one to describe a given plasmon mode with sufficient accuracy. This effective wave vector can be determined from the approximate resonance condition of the harmonic standing wave corresponding to the effective width ${{w_{{\rm{eff}}}}}$ of the plasmonic resonator. 

The external EM wave excites only plasmon modes with non-zero dipole moments, those with effective wave numbers  ${q_{x,{\rm{eff}}}} = \left( {2{p_x} - 1} \right){\pi }/{{{w_{{\rm{eff}}}}}}$, where  ${p_x} = 1,2,3...$ \cite{Mashinsky2024}. The effective width of a graphene nanoribbon ${{w_{{\rm{eff}}}}}$ exceeds its geometric width due to the fact that the plasmon fringing field extends out of the geometric boundaries of the nanoribbon.

Scattering of the incident EM wave, having the $x$-polarization of electric field, by the end edges of a the nanoribbon generally induces all components of the electric ${\bf{E}} = \left\{ {{E_x},{E_y},{E_z}} \right\}$ and magnetic ${\bf{H}} = \left\{ {{H_x},{H_y},{H_z}} \right\}$ field vectors, including those not contained in the incident wave. The electric field component ${E_y}$ leads to oscillations of electrons along the nanoribbon. However, due to the symmetry of the problem, these 2D sheet plasmon modes have zero dipole moment along the $y$-axis. Therefore, the effective wave numbers of these modes in the $y$-direction are given by the relation ${q_{y,{\rm{eff}}}} =2{p_y}{\pi }/{{{l_{{\rm{eff}}}}}}$, where ${p_y} = 1,2,3...$ and ${l_{{\rm{eff}}}}$ is  the effective length of the graphene nanobibbon. Note that the fringing fields at the end edges of the nanoribbon are the near fields oscillating across the nanoribbon at its end sections and hence the characteristic scale of this fringing field is of the order of $w$. Therefore, the effective length of very long nanoribbon is virtually equal to its geometric length of the strip $l$.  It is obvious that for  ${l} >  > {w_{{\rm{eff}}}}$, all 2D sheet plasmon modes have mixed parity of indices  $({p_x},{p_y})$ with a great number of indices ${p_y}$, forming a quasi-continuum of 2D plasmon modes.

\begin{figure*}
\includegraphics{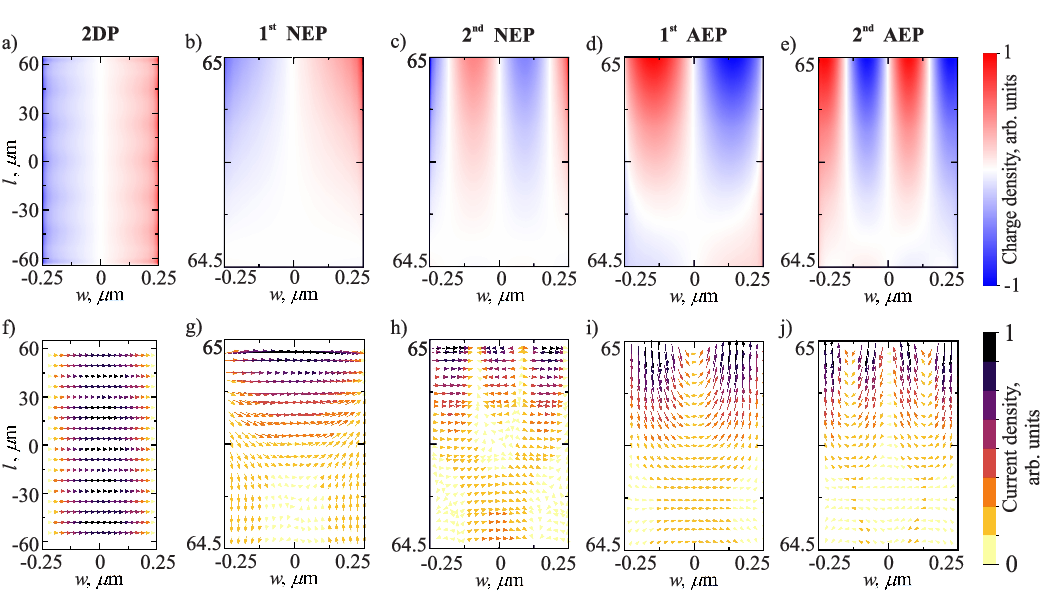}
\caption{\label{fig:2} Instantaneous distribution of the electric charge density (a-e) and electric current density (f-j) in graphene nanoribbon with width $w = 0.5$~$\mu$m for different plasmon modes. Blue and red colors correspond to the electric charges of opposite signs. (a, f) The fundamental 2DP mode, the entire length of graphene sheet is shown. (b, g) and (c, h) The first and second NEP modes, only the region near one end edge of graphene nanoribbon is shown. (d, i) and (e, j) The first and second AEP modes, only the region near one end edge of the nanoribbon is shown. The nanoribbon length-to-width ratios are shown not in scale for visual convenience.}
\end{figure*}

The absorption spectrum in Fig.~\ref{fig:1} shows the resonance of the fundamental 2D sheet plasmon mode (2DP) with $p_x = 1$ and $p_y = 0$, as well as a series of resonances at lower frequencies. Instantaneous distributions of the electric charge and current density oscillations in various resonant plasmon modes in graphene nanoribbon area are shown in Fig.~\ref{fig:2}.

\begin{figure}[b]
\includegraphics{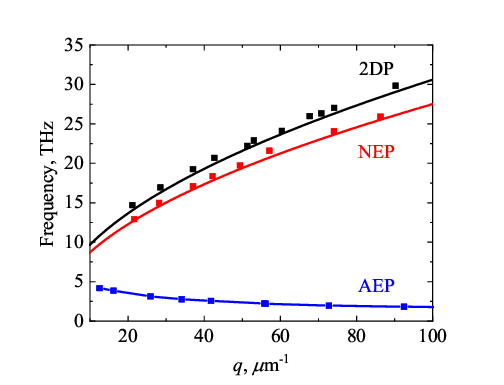}
\caption{\label{fig:3} Dispersions of 2DP, NEP and AEP modes. The squares mark the resonance frequencies calculated in the rigorous EM approach (black squares for 2DP, red squares for NEP, and blue squares for AEP). The black and red solid lines shows the dispersions of 2DP and NEP modes, respectively, calculated in the quasi-electrostatic approximation using Eq. (\ref{eq:1}) with the effective wave number ${q_{x,{\rm{eff}}}}$  as a fitting parameter. Prefactor $\alpha\simeq0.906$ is used in the right-hand side of Eq. (1) for NEP mode. The blue line for the AEP dispersion is the eye guide.}
\end{figure}

The dispersion relation for 2D sheet plasmon modes with $p_y = 0$, bouncing across the nanoribbon between its side edges, can be written in the quasi-electrostatic limit as \cite{Koppens2011}
\begin{equation}
{\omega _{{\rm{2DP}}}} \approx \frac{e}{\hbar }\sqrt {\frac{{{{\cal E}_{\rm{F}}}}}{{\pi {\varepsilon _0}\left( {{\varepsilon _1} + {\varepsilon _2}} \right)}}{q_{x,e{\rm{ff}}}}}, 
\label{eq:1}
\end{equation}
where ${{\cal E}_{\rm{F}}}$ is the Fermi energy in graphene, $\hbar$ is the reduced Planck constant, $e>0$ is the elementary charge, $\varepsilon_1$ and $\varepsilon_2$ are the permittivities of surrounding dielectric media, and $\varepsilon_0$ is the electric constant. The dispersion relation Eq.~(1) allows one to draw the dispersion curve (Fig. \ref{fig:3}) of 2D sheet plasmon mode with $p_y = 0$ calculating the frequencies of respective resonances and using the effective wave number $q_{x,\rm{eff}}$ as a fitting parameter. 

As seen in Fig.~\ref{fig:1}, besides the fundamental resonance of 2D sheet plasmon mode, the resonance of well-known edge plasmon mode with the normal dispersion (NEP) \cite{Volkov1985,Fetter1985,Wu1985,Fetter1986,Nazin1987,Volkov1988} is excited at the end sections of graphene nanoribbon at frequency slightly below the resonance of the fundamental 2D sheet plasmon mode. The distributions of oscillating electric charge and current densites in NEP modes are shown in Figs.~\ref{fig:2}(b,g) and 2(c,h). The discretization of the effective wave number of the NEP modes oscillating across the graphene nanoribbon at its end sections is similar to that of the wavenumber ${q_{x,{\rm{eff}}}}$  of the 2DP sheet mode, since the external electric field induces dipole oscillations both across the entire length of the nanoribbon and across its end sections, hence $q_{x,{\rm{eff}}}^{{\rm{(edge}})} = \left( {2{p_x} - 1} \right) {\pi }/{{w_{{\rm{eff}}}^{{\rm{(edge}})}}}$, where $p_x = 1,2,3…$ The only difference is that the effective width of the NEP mode, $w_{{\rm{eff}}}^{{\rm{(edge}})}$, does not generally coincide with the effective width of the 2DP sheet mode, ${w_{{\rm{eff}}}}$, due to strong inhomogeneities in the end edges of graphene nanoribbon. Because the edge plasmons exist only in the end sections of the nanoribbon, they are sufficiently distant from each other for long nanoribbon ($w \ll l$). Due to this fact, the edge plasmons are clearly seen only in a long nanoribbon, however their fields strongly overlap in a short ($w \approx l$) nanoribbon forming a combined 2D sheet plasmon mode in short nanoribbon area. The frequency of NEP calculated within the framework of the quasi-electrostatic approach \cite{Volkov1988,Zabolotnykh2016} is lower than the frequency of the 2DP, ${\omega _{{\rm{NEP}}}} = \alpha {\omega _{{\rm{2DP}}}},$ where $\alpha  \simeq 0.906$, indepedently of a value of the wave vector. It means that the NEP dispersion can be also readily described by Eq. (1) with $q_{x,\rm{eff}}^{\rm{edge}} > q_{x,\rm{eff}}$. Indeed, the resonance frequency of the fundamental NEP mode (${p_x} = 1$) calculated using our EM approach, is approximately equal to 0.9 of the resonance frequency of the fundamental 2DP sheet mode (see Figs.~\ref{fig:1} and~\ref{fig:3}), which is in good agreement with the predictions of the quasi-electrostatic model. 

Note that the frequency of the edge plasmon must be lower than the frequency of the 2DP sheet mode (for the same plasmon wave vector). Only if this condition is met, there will be no leakage of the edge plasmon into the plane of the 2DES via excitation of 2DP sheet modes. However, this requirement is only necessary condition for the existence of the edge plasmon. To the best of our knowledge, sufficient condition for the existence of edge plasmons and magnetoplasmons in the 2DES has not been formulated so far in general form due to theoretical complexity of the problem. This condition and, therefore, the physical mechanisms of existence of the edge plasmons are most likely differ in the presence of an external magnetic field and without it. 

It was mentioned in Ref.~\cite{Fetter1985} (though unexplained in detail) that the edge magnetoplasmon on the fringe of a half-plane of 2DES is similar to the surface magnetoplasmon on the boundary of three-dimensional (3D) plasma. What kind of similarities are there in those waves except the localization of their fields across the propagation direction?  A qualitative explanation for emergence of the edge magnetoplasmon, involving the semi-circular electric current trajectories bouncing along the boundary of 2DES, was proposed in  \cite{Volkov1988}. Obviously, this qualitative physical picture is not applicable to the case of zero external magnetic field. What does make the edge plamon stick to the 2DES boundary at zero magnetic field then? This question could be answered qualitatively as the following. In a common approach for describing the plasmon excitation localised at the interface of two different regions of the structure, the effective permittivity that characterizes the polarizability of the interface is introduced that takes into account the EM properties of the surroundings. If such quantity can be introduced, then the condition of its zero is the sufficient condition for the existence of a localized plasma wave at the interface. The effective permittivity $\tilde \varepsilon (\omega ,q)$ of infinite 2DES depends on the dynamic conductivity of 2DES, $\sigma (\omega )$, frequency and wave vector of the 2D sheet plasmon, and the dielectric constants ${\varepsilon _1}$ and ${\varepsilon _2}$ of the media surrounding the 2DES  \cite{Stern1967,Theis1980}. In the case of ${\varepsilon _1} = {\varepsilon _2} = 1$ the effective permittivity is \cite{Ando1978} $\tilde \varepsilon (\omega ,q) = {\varepsilon _0} + i {q} \sigma (\omega )/(2\omega)$.
Let us approximately assume that the effective permittivity of the 2DES edge ${\tilde \varepsilon ^{{\rm{(edge)}}}}(\omega ,q)$ is the arithmetical mean of that in the region of 2DES and that in free space. Because $\varepsilon(\omega,q)  = \varepsilon_0$ in free space, this yields:
${\tilde \varepsilon ^{{\rm{(edge)}}}}(\omega ,q) = {\varepsilon _0} + i {q} \sigma (\omega )/(4\omega).$
Neglecting losses and considering that the dynamic conductivity of graphene in the THz frequency is determined entirely by its intraband part $\sigma (\omega ) = i{e^2}{{\cal E}_{\rm{F}}}/(\pi {\hbar ^2}\omega )$,  we get
\[{\tilde \varepsilon ^{{\rm{(edge)}}}}(\omega ,q) = {\varepsilon _0} - \frac{{q{e^2}{{\cal E}_{\rm{F}}}}}{{4\pi {\hbar ^2}{\omega ^2}}}.\]
Using the condition ${\tilde \varepsilon ^{{\rm{(edge)}}}}(\omega ,q) = 0$, we find the edge plasmon frequency
\[{\omega ^{{\rm{(edge)}}}}(q) = \frac{e}{{2\hbar }}\sqrt {\frac{{{{\cal E}_{\rm{F}}}}}{{\pi {\varepsilon _0}}}q} .\]
The obtained edge plasmon frequency is ${\omega ^{{\rm{(edge)}}}}(q) \approx 0.7{\omega _{{\rm{2DP}}}}(q)$, which, despite greatly simplified intuitive definition of the effective permittivity of the 2DES edge that we used, is nevertheless a quite reasonable value compared to the results of a rigorous (rather cumbersome and physically opaque) solution ${\omega ^{{\rm{(edge)}}}}(q) = (0.8 \div 0.9){\omega _{{\rm{2DP}}}}(q)$  \cite{Fetter1985,Volkov1985,Volkov1988}. Note that this "rigorous" result differs slightly in the cited papers due to different  approximations adopted there. Note that taking into account the EM retardation  \cite{Zabolotnykh2016} generally preserves the this ratio of the frequencies.

In the EM absorption spectra, the higher resonances of the NEP modes occur at frequencies ${\omega ^{{\rm{(edge)}}}}({q_{x,{\rm{eff}}}}) \simeq 0.9{\omega _{{\rm{2DP}}}}({q_{x,{\rm{eff}}}})$ below each subsequent resonance of the 2DP mode (the higher resonances of the NEP and 2DP modes are not shown in Fig.~\ref{fig:1}). 

Intriguinly, one can see a series of unknown resonances in the EM absorption spectrum in Fig.~\ref{fig:1} at frequencies even below the frequency of the fundamental NEP resonance. Driven by the necessary condition for existence of the edge plasmon, we may perceive that those are the resonances of some sort of the edge plasmons. As attested by the distributions of the oscillating electric charge and current densities in the end section of graphene nanoribbon see Figs.~\ref{fig:2}(d, e, i , j), those resonances indeed correspond to the excitation of edge plasmon modes. An unusual fact however is that these resonances exhibit an anomalous dispersion, since the resonances of those modes with larger effective wave numbers arise at lower frequencies (see also Fig.~\ref{fig:3}). Because of that, we term these modes as the anomalous edge plasmons (AEP).

Using the frequencies of absorption resonances shown in Fig.~\ref{fig:1}, the dispersion curves for various plasmon modes can be reconstructed. They are plotted in Fig.~\ref{fig:3}. The dispersion relations for 2DP and NEP modes are in good agreement with quasi-electrostatic dispersion Eq.~(\ref{eq:1}), when using the effective wave number as a fitting parameter. We also use the calculated frequencies of higher resonances of 2DP and NEP modes (not shown in Fig.~\ref{fig:1}) to have more points on the dispersion curves. Note that the effective wave numbers of higher plasmon modes are getting closer to the geometric width of graphene microribbon. Because the analitical form of dispersion relation for AEP modes is unknown, we determined their wave numbers by measuring the internode distances in the electric charge density distributions for various AEP modes. The blue line for the dispersion of AEP mode is given as the eye guide in Fig.~\ref{fig:3}.     

Figures~\ref{fig:2}(f-j) show the instantaneous distributions of the oscillating electric current density in various plasmon modes. A fundamental difference between these distributions for NEP and AEP modes is clerly seen. A comparison of charge and current oscillation in Fig.~\ref{fig:2} reveals that, in NEP mode, the electric current lines begin and terminate at electric charges accumulated in inner points of the nanoribbon area, though in close proximity to the end edge of the nanoribbon, which is a characteristic feature of NEP mode. In contrast, the electric current lines for AEP modes begin and terminate at the electric charges accomulated strictly on the nanoribbon end edge. Note that similar distributions of oscillating electric currents are characteristic of surface plasmons propagating along the boundary of 3D plasma. It is well-known that the accumulation of electric charges is fundamentally prohibited in the bulk of 3D conductive medium, whereas the accumulation of electric charges can occur only on the boundary of 3D conductive medium  (see Sec. 1.7 in \cite{Stretton1941}). In the same time, despite the crutial differerence of the electric current distribitions in NEP and AEP modes, the electric charges can accumulate inside 2D nanoribbon area for both these edge plasmon modes.

For a regular straight edge of  infinite half-plane of 2DES, the edge plasmons are well-defined wave excitations because they do not leak into the 2DES plane. However, in the structure we consider, the end edges of graphene nanoribbon are not regular and infinite. Therefore, the edge plasmons, undergo scattering at the side angles of graphene nanoribbon in its end sections interacting with 2DP sheet modes. In this regard, the NEP and AEP modes are examples of bound states in the continuum \cite{Hsu2016,Koshelev2023}. For a truncated nanoribbon, NEP and AEP modes excited at its end edges couple to the quasi-continuum of the 2DP sheet modes of a long graphene nanoribbon. Scrutiny of the electric charge and current density distributions show that this effect is more pronounced for AEP mode. The interaction of edge and 2D sheet plasmons also leads to the emergence of additional hybrid resonances, like that excited between the resonances of the fundamental 2DP sheet mode and NEP modein the absorption spectrum in Fig.~\ref{fig:1}, which cannot be identified as resonances of individual 2D sheet or edge plasmon modes.    

The final question about the physical cause of the anomalous dispersion of the edge AEP mode remains challenging. Anomalous dispersion is characteristic of a backward wave, in which the flux of EM energy is opposite to the phase velocity of the wave. Although it is not entirely clear how to rigorously calculate the EM energy flux in an individual AEP mode due to rather complex interaction of various types of plasmon modes in a long graphene nanoribbon, the following qualitative observations can be made. When the effective permittivity of 2DES edge, introduced above is zero (this is the condition for existence of the edge plasmon), the effective permittivity of the 2DES plane is negative. This implies that the EM energy flow of the edge plasmon in the 2DES region is directed opposite to the EM energy flow in free space outside the half-plane of 2DES, where the effective permittivity is positive and hence the direction of the EM energy flow coincides with the direction of the phase velocity of the edge mode there. For NEP mode, the  energy flow in the region of the 2DES half-plane is smaller than that in free space outside the 2DES half-plane and hence the NEP is a direct wave. It is very likely that for AEP mode the situation is reversed and the energy in the region
of the 2DES half-plane is larger than that in free space outside the 2DES half-plane, which could explain its anomalous dispersion. It is well-known that the EM surface wave can be described as the Brewster refraction on the surface for complex angle of incidence (see Sec. 9.13  in \cite{Stretton1941}). As this concept applied to a specific case of the backward EM wave, the edge AEP mode can be also explained as the negative Brewster refraction of the backward wave on the refracting boundary, the phenomenon known since long ago \cite{schuster1904}.  

We predict the existence of a previously unknown type of edge plasmons localized at the end edges of truncated graphene nanribbon. Remarkably, in distinction from the well-known edge plasmon with normal dispersion, these plasmons exhibit the anomalous dispersion and strongly couple to the quasi-continuum of 2D sheet plasmon modes of a long graphene nanoribbon. The electric current density distributions of the anomalous edge plasmons resemble those of the surface plasmons on the boundary of 3D plasma medium. A qualitative comparative explanation of the properties of two different types of edge plasmons is given. These results demonstrate that the finite geometry of a graphene nanoribbon can substantially modify its edge-plasmon spectrum through coupling to the quasi-continuum of sheet-plasmon modes. The resulting anomalous edge-plasmon resonances provide an additional degree of freedom for controlling the terahertz electromagnetic response of graphene structures. This effect may be relevant to the design of compact THz resonators and plasmonic components based on graphene nanostructures.

The work was carried out with the support of the Russian Science Foundation (No. 22-19-00611-$\Pi$, https://rscf.ru/project/22-19-00611/.

\bibliography{fateev}

@PREAMBLE{
 "\providecommand{\noopsort}[1]{}" 
 # "\providecommand{\singleletter}[1]{#1}%" 
}

@ARTICLE{Chen2012,
  author       = "Chen, Jianing and Badioli, Michela and Alonso-González, Pablo and Thongrattanasiri, Sukosin and Huth, Florian and Osmond, Johann and Spasenović, Marko and Centeno, Aitor and Pesquera, Alberto and Godignon, Philippe and Elorza, Amaia Zurutuza and Camara, Nicolas and García de Abajo, F. Javier and Hillenbrand, Rainer and Koppens, Frank H. L.",
  title        = "Optical nano-imaging of gate-tunable graphene plasmons",
  journal      = "Nature",
  volume       = "487",
  pages        = "77",
  year         = "2012",
  doi          = "10.1038/nature11254"
}

@ARTICLE{Ju2011,
  author       = "Ju, Long and Geng, Baisong and Horng, Jason and Girit, Caglar and Martin, Michael and Hao, Zhao and Bechtel, Hans A. and Liang, Xiaogan and Zettl, Alex and Shen, Y. Ron and Wang, Feng",
  title        = "Graphene plasmonics for tunable terahertz metamaterials",
  journal      = "Nat. Nanotechnol.",
  volume       = "6",
  pages        = "630",
  year         = "2011",
  doi          = "10.1038/nnano.2011.146"
}

@ARTICLE{Crassee2012,
   author       = "I. Crassee and M. Orlita and M. Potemski and A. L. Walter and M. Ostler and T. Seyller and I. Gaponenko and J. Chen and A. B. Kuzmenko",
   title        = "Intrinsic terahertz plasmons and magnetoplasmons in large scale monolayer graphene",
   journal      = "Nano Lett.",
   volume       = "12",
   pages        = "2470", 
   year         = "2012",
}

@ARTICLE{Yan2012,
   author       = "H. Yan and X. Li and B. Chandra and G. Tulevski and Y. Wu and M. Freitag and W. Zhu and P. Avouris and F. Xia",
   title        = "Tunable infrared plasmonic devices using graphene/insulator stacks",
   journal      = "Nat. Nanotechnol.",
   volume       = "7",
   pages        = "330",
   year         = "2012",
}

@ARTICLE{Woessner2015,
  author       = "Woessner, Achim and Lundeberg, Mark B. and Gao, Yuanda and Principi, Alessandro and Alonso-González, Pablo and Carrega, Matteo and Watanabe, Kenji and Taniguchi, Takashi and Vignale, Giovanni and Polini, Marco and Hone, James and Hillenbrand, Rainer and Koppens, Frank H. L.",
  title        = "Highly confined low-loss plasmons in graphene-boron nitride heterostructures",
  journal      = "Nat. Mater.",
  volume       = "14",
  pages        = "421",
  year         = "2015",
  doi          = "10.1038/nmat4169"
}

@ARTICLE{Wunsch2006,
   author       = "B. Wunsch and T. Stauber and F. Sols and F. Guinea",
   title        = "Dynamical polarization of graphene under finite doping",
   journal      = "New J. Phys.",
   volume       = "8",
   pages        = "318", 
   year         = "2006",
}

@ARTICLE{Hwang2007,
   author       = "E. H. Hwang and S. Das Sarma",
   title        = "Dielectric function, screening, and plasmons in two-dimensional graphene",
   journal      = "Phys. Rev. B",
   volume       = "75",
   pages        = "205418",
   year         = "2007",
}

@ARTICLE{Fetter1985,
   author       = "A. Fetter",
   title        = "Edge magnetoplasmons in a bounded two-dimensional electron fluid",
   journal      = "Phys. Rev. B", 
   volume       = "32",
   pages        = "7676",
   year         = "1985",
}

@ARTICLE{Fetter1986,
   author       = "A. L. Fetter", 
   title        = "Edge magnetoplasmons in a two-dimensional electron fluid confined to a half-plane",
   journal      = "Phys. Rev. B",
   volume       = "33", 
   pages        = "3717",
   year         = "1986",
}

@ARTICLE{Wu1985,
   author       = "J. W. Wu and P. Hawrylak and J. J. Quinn",
   title        = "Charge-Density Excitation on a Lateral Surface of a Semiconductor Superlattice and Edge Plasmons of a Two-Dimensional Electron Gas",
   journal      = "Phys. Rev. Lett.",
   volume       = "55",
   pages        = "879",
   year         = "1985",
}

@ARTICLE{Volkov1988,
   author       = "V. Volkov and S. Mikhailov",
   title        = "Edge magnetoplasmons: low-frequency weakly damped excitations in inhomogeneous two-dimensional electron systems",
   journal      = "Sov. Phys. JETP",
   volume       = "67", 
   pages        = "1639",
   year         = "1988",
}

@ARTICLE{Nazin1987,
   author       = "S. S. Nazin and N. I. Shikina and V. B. Shikin",
   title        = "Edge plasmons in a two-dimensional bounded plasma",
   journal      = "Sov. Phys. JETP",
   volume       = "655",
   pages        = "925", 
   year         = "1987",
}

@ARTICLE{Allen1983,
  author       = "S. J. Allen and H. L. St{\"{o}}rmer and J. C. M. Hwang",
   title        = "Dimensional resonance of the two-dimensional electron gas in selectively doped {G}a{A}s/{A}l{G}a{A}s heterostructures",
   journal      = "Phys. Rev. B",
   volume       = "28",
   pages        = "4875",
   year         = "1983",
}

@ARTICLE{Mast1985,
   author       = "D. B. Mast and A. J. Dahm and A. L. Fetter",
   title        = "Observation of bulk and edge magnetoplasmons in a two-dimensional electron fluid",
   journal      = "Phys. Rev. Lett.",
   volume       = "54", 
   pages        = "1706",
   year         = "1985",
}

@ARTICLE{Glattli1985,
   author       = "D. C. Glattli and E. Y. Andrei and G. Deville and J. Poitrenaud and F. I. B. Williams",
   title        = "Dynamical hall effect in a two-dimensional classical plasma",
   journal      = "Phys. Rev. Lett.",
   volume       = "54",
   pages        = "1710", 
   year         = "1985",
}

@ARTICLE{Novoselov2004,
   author       = "K. S. Novoselov and A. K. Geim and S. V. Morozov and D. Jiang and Y. Zhang and S. V. Dubonos and I. V. Grigorieva and A. A. Firsov",
   title        = "Electric Field Effect in Atomically Thin Carbon Films", 
   journal      = "Science",
   volume       = "306",
   pages        = "666",
   year         = "2004",
}

@ARTICLE{Novoselov2005,
   author       = "K. S. Novoselov  and A. K. Geim  and S. V. Morozov  and D. Jiang  and M. I. Katsnelson and I. V. Grigorieva  and S. V. Dubonos and A. A. Firsov ",
    title        = "Two-dimensional gas of massless dirac fermions in graphene", 
   journal      = "Nature",
   volume       = "438",
   number	= "7065",
   pages        = "197--200",
   year         = "2005",
}

@ARTICLE{Jablan2009,
   author       = "M. Jablan and H. Buljan and M. Solja{\v{c}}i{\'{c}}",
   title        = "Plasmonics in graphene at infrared frequencies",
   journal      = "Phys. Rev. B",
   volume       = "80",
   pages        = "245435",
   year         = "2009",
}

@ARTICLE{Fei2015,
  author       = "Fei, Z. and Goldflam, M. D. and Wu, J.-S. and Dai, S. and Wagner, M. and McLeod, A. S. and Liu, M. K. and Post, K. W. and Zhu, S. and Janssen, G. C. A. M. and Fogler, M. M. and Basov, D. N.",
  title        = "Edge and Surface Plasmons in Graphene Nanoribbons",
  journal      = "Nano Lett.",
  volume       = "15",
  pages        = "8271",
  year         = "2015",
  doi          = "10.1021/acs.nanolett.5b03834"
}

@ARTICLE{Bao2016,
   author       = "Z. W. Bao and H.-W. Wu and Y. Zhou",
   title        = "Edge plasmons in monolayer black phosphorus",
   journal      = "Appl. Phys. Lett.",
   volume       = "109",
   pages        = "241902", 
   year         = "2016",
}

@ARTICLE{Li2017,
   author       = "P. Li and I. Dolado and F. J. Alfaro-Mozaz and A. Y. Nikitin and F. Casanova and L. E. Hueso and S. V{\'{e}}lez and R. Hillenbrand",
   title        = "Optical nanoimaging of hyperbolic surface polaritons at the edges of van der Waals materials",
   journal      = "Nano Lett.",
   volume       = "17",
   pages        = "228",
   year         = "2017",
}

@ARTICLE{Huang2021,
   author       = "W. Huang and F. Sun and Z. Zheng and T. G. Folland and X. Chen and H. Liao and N. Xu and J. D. Caldwell and H. Chen and S. Deng",
   title        = "Van der Waals Phonon Polariton Microstructures for Configurable Infrared Electromagnetic Field Localizations",
   journal      = "Adv. Sci.",
   volume       = "8",
   pages        = "2004872",
   year         = "2021",
}

@ARTICLE{Duan2022,
  author       = "Duan, Jiahua and Alfaro-Mozaz, Francisco Javier and Taboada-Gutiérrez, Javier and Dolado, Irene and Álvarez-Pérez, Gonzalo and Titova, Elena and Bylinkin, Andrei and Tresguerres-Mata, Ana Isabel F. and Martín-Sánchez, Javier and Liu, Song and Edgar, James H. and Bandurin, Denis A. and Jarillo-Herrero, Pablo and Hillenbrand, Rainer and Nikitin, Alexey Y. and Alonso-González, Pablo",
  title        = "Active and Passive Tuning of Ultranarrow Resonances in Polaritonic Nanoantennas",
  journal      = "Adv. Mater.",
  volume       = "34",
  pages        = "2104954",
  year         = "2022",
  doi          = "10.1002/adma.202104954"
}

@ARTICLE{DeFazio2019,
   author       = "D. {De Fazio} and D. G. Purdie and A. K. Ott and P. Braeuninger-Weimer and T. Khodkov and S. Goossens and T. Taniguchi and K. Watanabe and P. Livreri and F. H. L. Koppens and S. Hofmann and I. Goykhman and A. C. Ferrari and A. Lombardo",
   title        = "High-Mobility, Wet-Transferred Graphene Grown by Chemical Vapor Deposition",
   journal      = "ACS Nano",
   volume       = "13",
   number       = "8",
   pages        = "8926--8935",
   year         = "2019",
}

@ARTICLE{Mashinsky2024,
   author       = "K. V. Mashinsky and V. V. Popov and D. V. Fateev",
   title        = "Complete electromagnetic consideration of plasmon mode excitation in graphene rectangles by incident terahertz wave",
   journal      = "Sci. Rep.",
   volume       = "14",
   pages        = "7546",
   year         = "2024",
}

@ARTICLE{Jang2014,
   author       = "M. S. Jang and V. W. Brar and M. C. Sherrott and J. J. Lopez and L. Kim and S. Kim and M. Choi and H. A. Atwater",
   title        = "Tunable large resonant absorption in a midinfrared graphene Salisbury screen",
   journal      = "Phys. Rev. B",
   volume       = "90",
   pages        = "165409",
   year         = "2014",
}

@ARTICLE{Koppens2011,
   author       = "F. H. L. Koppens and D. E. Chang and F. J. Garc{\'{i}}a De Abajo",
   title        = "Graphene plasmonics: A platform for strong light-matter interactions",
   journal      = "Nano Lett.",
   volume       = "11",
   pages        = "3370",
   year         = "2011",
}

@ARTICLE{Zabolotnykh2016,
   author       = "A. A. Zabolotnykh and V. A. Volkov",
   title        = "Edge plasmon-polaritons on a half-plane",
   journal      = "JETP Letters",
   volume       = "104", 
   pages        = "424",
   year         = "2016",
}

@ARTICLE{Stern1967,
   author       = "F. Stern",
   title        = "Polarizability of a two-dimensional electron gas",
   journal      = "Phys. Rev. Lett.",
   volume       = "18",
   pages        = "546", 
   year         = "1967",
}

@ARTICLE{Theis1980,
   author       = "T. N. Theis",
   title        = "Plasmons in inversion layers",
   journal      = "Surf. Sci.",
   volume       = "98",
   pages        = "515",
   year         = "1980",
}

@ARTICLE{Ando1978,
   author       = "T. Ando",
   title        = "Theory of magnetoplasmon resonance lineshape in the silicon inversion layer",
   journal      = "Solid State Commun.",
   volume       = "27",
   pages        = "895",
   year         = "1978",
}

@ARTICLE{Volkov1985,
   author       = "V. A. Volkov and S. A. Mikhailov",
   title        = "Theory of edge magnetoplasmons in a 2D electron gas",
   journal      = "Pis'ma Zh. Exp. Teor. Fiz.",
   volume       = "42",
   pages        = "450",
   year         = "1985",
}

@BOOK{Stretton1941,
   author       = "J. A. Stretton",
   title        = "Electromagnetic Theory",
   publisher    = "McGraw-Hill Book Company, Inc.",
   address      = "New York and London", 
   year         = "1941",
}

@ARTICLE{Hsu2016,
   author       = "C. W. Hsu and B. Zhen and A. D. Stone and J. D. Joannopoulos and M. Soljacic",
   title        = "Bound states in the continuum",
   journal      = "Nat. Rev. Mater.",
   volume       = "1",
   pages        = "16048",
   year         = "2016",
}

@ARTICLE{Koshelev2023,
   author       = "K. L. Koshelev and Z. F. Sadrieva and A. A. Shcherbakov and Y. S. Kivshar and A. A. Bogdanov",
   title        = "Bound states in the continuum in photonic structures",
   journal      = "Phys. Usp.",
   volume       = "66",
   pages        = "494",
   year         = "2023",
}

@ARTICLE{Chaplik1985,
   author       = "A. V. Chaplik",
   title        = "Absorption and emission of electromagnetic waves by two-dimensional plasmons",
   journal      = "Surf. Sci. Rep.",
   volume       = "5",
   pages        = "289",
   year         = "1985",
}

@ARTICLE{Falkovsky2008,
   author       = "L. A. Falkovsky",
   title        = "Optical properties of graphene and IV–VI semiconductors",
   journal      = "Physics-Uspekhi",
   volume       = "51(9)",
   pages        = "887",
   year         = "2008",
}

@ARTICLE{Hanson2008,
   author       = "G. W. Hanson",
   title        = "Dyadic Green's functions and guided surface waves for a surface conductivity model of graphene",
   journal      = "J. Appl. Phys.",
   volume       = "103",
   pages        = "064302",
   year         = "2008",
}

@ARTICLE{Grigorenko2012,
   author       = "A. N. Grigorenko and M. Polini and K. S. Novoselov",
   title        = "Graphene plasmonics",
   journal      = "Nature Photon.",
   volume       = "6",
   pages        = "749--758",
   year         = "2012",
}

@ARTICLE{Low2014,
   author       = "T. Low and P. Avouris",
   title        = "Graphene plasmonics for terahertz to mid-infrared applications",
   journal      = "ACS Nano",
   volume       = "8",
   pages        = "1086--1101",
   year         = "2014",
}

@ARTICLE{GarciaDeAbajo2014,
   author       = "F. J. García de Abajo",
   title        = "Graphene plasmonics: challenges and opportunities",
   journal      = "ACS Photon.",
   volume       = "1",
   pages        = "135--152",
   year         = "2014",
}

@ARTICLE{Cui2021,
   author       = "L. Cui and J. Wang and M. Sun",
   title        = "Graphene plasmon for optoelectronics",
   journal      = "Rev. Phys.",
   volume       = "6",
   pages        = "100054",
   year         = "2021",
}

@ARTICLE{Nikitin2011,
   author       = "A. Yu. Nikitin and F. Guinea and F. J. García-Vidal and L. Martín-Moreno",
   title        = "Edge and waveguide terahertz surface plasmon modes in graphene microribbons",
   journal      = "Phys. Rev. B",
   volume       = "84",
   pages        = "161407(R)",
   year         = "2011",
}

@ARTICLE{Hou2016,
   author       = "Haowen Hou and Jinghua Teng and Tomás Palacios and Soojin Chua",
   title        = "Edge plasmons and cut-off behavior of graphene nano-ribbon waveguides",
   journal      = "Opt. Commun.",
   volume       = "370",
   pages        = "226--230",
   year         = "2016",
}

@ARTICLE{CastroNeto2009,
   author       = "A. H. Castro Neto and F. Guinea and N. M. R. Peres and K. S. Novoselov and A. K. Geim",
   title        = "The electronic properties of graphene",
   journal      = "Rev. Mod. Phys.",
   volume       = "81",
   pages        = "109--162",
   year         = "2009",
}

@ARTICLE{Nikitin2016,
   author       = "A. Y. Nikitin and P. Alonso-González and S. Vélez and S. Mastel and A. Centeno and A. Pesquera and A. Zurutuza and F. Casanova and L. E. Hueso and F. H. L. Koppens and R. Hillenbrand",
   title        = "Real-space mapping of tailored sheet and edge plasmons in graphene nanoresonators",
   journal      = "Nature Photon.",
   volume       = "10",
   pages        = "239--243",
   year         = "2016",
}

@ARTICLE{Wang2021,
   author       = "X. Wang and Z. Zheng and N. Xu and W. Wang and H. Chen and S. Deng",
   title        = "A Nano-Imaging Study of Graphene Edge Plasmons with Chirality-Dependent Dispersions",
   journal      = "Adv. Optical Mater.",
   volume       = "9",
   pages        = "2100207",
   year         = "2021",
}

@article{Fei2012,
  author  = {Fei, Z. and Rodin, A. S. and Andreev, G. O. and Bao, W. and
             McLeod, A. S. and Wagner, M. and Zhang, L. M. and Zhao, Z. and
             Thiemens, M. and Dominguez, G. and Fogler, M. M. and
             Neto, A. H. Castro and Lau, C. N. and Keilmann, F. and
             Basov, D. N.},
  title   = {Gate-tuning of graphene plasmons revealed by infrared nano-imaging},
  journal = {Nature},
  volume  = {487},
  number  = {7405},
  pages   = {82--85},
  year    = {2012},
  doi     = {10.1038/nature11253},
 }

@book{schuster1904,
  author = {Schuster, A.},
  title = {An Introduction to the Theory of Optics},
  publisher = {E. Arnold},
  address = {London},
  year = {1904},
  pages = {Chap. XIII}
}

@article{nazin1988edge,
  title = "Edge magnetoplasmons in an electron system at a helium surface; long-wavelength asymptotic spectrum",
  author = "Nazin, S. S. and Shikin, V. B.",
  journal = "Sov. Phys. JETP",
  volume = "67",
  pages = "288",
  year = "1988",
  publisher = "American Institute of Physics",
  note = "[ZhETF \textbf{94}, 133 (1988)]"
}

@article{shikin1989edge,
  title = "Edge magnetoplasmons at a periodically perturbed boundary of a {2D} conducting system",
  author = "Shikin, V. B.",
  journal = "Sov. Phys. JETP",
  volume = "68",
  pages = "873",
  year = "1989",
  publisher = "American Institute of Physics",
  note = "[ZhETF \textbf{95}, 1513 (1989)]"
}

@article{mikhailov1995magnetoplasma,
  title = "Magnetoplasma excitations of nonuniform {2D} electron systems in a strong magnetic field",
  author = "Mikhailov, S. A.",
  journal = "JETP Lett.",
  volume = "61",
  pages = "418",
  year = "1995",
  publisher = "American Institute of Physics"
}

@misc{supp,
  note = "See Supplemental Material at [URL will be inserted by publisher]."
}

\end{document}